\documentclass[journal]{IEEEtran}
\usepackage{amssymb}
\usepackage{amsmath} 
\usepackage{amsthm}
\usepackage{xcolor}
\usepackage{cite}
\usepackage{booktabs}
\usepackage{caption} 
\usepackage{graphicx} 
\usepackage{threeparttable}
\usepackage{subcaption} 
\usepackage{hyperref}
\theoremstyle{remark}
\newtheorem{remark}{Remark}
\theoremstyle{definition}

\usepackage{tabularx}
\usepackage{booktabs}
\usepackage[normalem]{ulem}
\newcolumntype{L}{>{\raggedright\arraybackslash}X}
\usepackage{array, threeparttable, tabularx, booktabs, caption}

\begin{document}
\title{Posterior-Rooted Scenario Generation for HMDP-MPC Decision-Making under Latent-Agent Uncertainty}

\author{Siyuan~Li\textsuperscript{a},
  Chengyuan~Liu\textsuperscript{a,*},
  Xuefang~Li\textsuperscript{b},
  and Wen-Hua~Chen\textsuperscript{c}%
  \thanks{*Corresponding author: Chengyuan Liu (e-mail: c.liu10@lboro.ac.uk).}%
  \\[0.6em]
  \begin{minipage}{0.98\textwidth}
    \centering\normalfont\small
    \textsuperscript{a}\,Department of Aeronautical and Automotive Engineering, Loughborough University, Loughborough, UK\\[1.5pt]
    \textsuperscript{b}\,School of Intelligent Systems Engineering, Shenzhen Campus of Sun Yat-sen University, Shenzhen 518107, China\\[1.5pt]
    \textsuperscript{c}\,Department of Aeronautical and Aviation Engineering, The Hong Kong Polytechnic University, Hong Kong
  \end{minipage}%
}

\maketitle

\begin{abstract}
Safe decision-making under uncertain agent behaviour requires an ego agent to account for surrounding agents  with latent behavioural modes and diverse future evolutions. This paper proposes a decision-making framework that integrates a hybrid Markov decision process  with model predictive control, and preserves uncertainty over current surrounding agent modes by treating posterior-supported behavioural hypotheses as distinct roots for scenario generation. Recursive Bayesian inference maintains posterior mode probabilities and mode-conditioned Gaussian state estimates, which provide the initial conditions for scenario generation. Unlike approaches that commit to a single mode or collapse multiple hypotheses into a mixed prediction, the proposed framework propagates these roots into plausible future behavioural and motion evolutions and reduces them to a compact scenario set for chance-constrained ego agent decision-making. 
The framework is evaluated in autonomous driving through a controlled cut-in simulation and
212 naturalistic cut-in replays from the highD dataset.   The results show that the framework retains plausible behavioural alternatives during surrounding agent mode transitions and supports context-dependent ego agent decisions through multimodal scenario prediction.

\end{abstract}


\IEEEpeerreviewmaketitle

\section{Introduction}

Autonomous systems are increasingly deployed in complex and dynamic environments across a broad range of applications with stringent safety requirements, including autonomous driving~\cite{tang2022prediction,wang2023decision}, mobile and intralogistics robotics~\cite{zhu2022flexible,fragapane2021planning}, and multi-UAV systems~\cite{jia2025multi}. In these shared environments, an ego agent (EA) interacts with surrounding agents (SAs) whose future behaviours and motions cannot be predicted with certainty. Because the safety and feasibility of a candidate EA decision depend on how the EA interacts with these uncertain SA evolutions, reliable decision-making requires each candidate decision to be evaluated against multiple plausible SA futures.

Constructing these plausible future evolutions is challenging because the uncertainty associated with an SA is both hybrid and sequential~\cite{wang2025high}. At each decision instant, the high-level behavioural mode of an SA, such as its manoeuvre stage, task phase, or interaction mode, is generally latent and must be inferred from noisy dynamic state measurements. This mode plays a central role in prediction, because it determines both the admissible future mode transitions and the corresponding mode-dependent continuous dynamics.
Since the current mode cannot generally be identified with certainty, it is more appropriately represented by a posterior distribution over the candidate modes, with multiple hypotheses potentially remaining plausible simultaneously.  Over the prediction horizon, each plausible mode hypothesis may give rise to different admissible mode-transition paths, resulting in multiple behavioural and motion evolutions. Meanwhile, the dynamic state associated with each evolution remains uncertain due to measurement noise, modelling errors, and dynamic variability. Consequently, predicting the future evolution of an SA requires the joint consideration of uncertainty in its current behavioural mode, future mode transitions, and mode-conditioned dynamics.

Existing studies represent SA uncertainty at different levels of abstraction. Trajectory-oriented methods represent future continuous motion through deterministic trajectories or multimodal motion distributions predicted from historical observations, scene context, and interaction information~\cite{huang2022survey,karle2022scenario,wang2022probabilistic}. Mode- or intent-oriented methods describe possible behavioural evolutions by estimating the probabilities of abstract hypotheses, such as task-related actions~\cite{zhang2021hybrid}, interaction intentions~\cite{benrachou2022use,ding2019predicting}, or manoeuvre classes~\cite{mozaffari2020deep,guo2025vehicle,chen2025efficient}. More recent approaches associate multiple manoeuvre hypotheses with their corresponding motion trajectories~\cite{mozaffari2023multimodal,cui2019multimodal}, and some studies further incorporate such multimodal predictions into downstream motion planning~\cite{zhou2023interaction}. However, these approaches do not generally make explicit how posterior uncertainty in the current latent mode governs the initialisation, weighting, and multi-step propagation of future mode-transition branches and their associated dynamic state predictions. A systematic mechanism is therefore needed to transfer this posterior uncertainty into structured finite-horizon scenarios for downstream planning.

Recursive Bayesian filtering provides a principled means of characterizing uncertainty in the current latent mode. In particular, interacting multiple model (IMM) estimators maintain posterior mode probabilities together with the corresponding mode-conditioned dynamic state estimates from noisy observations~\cite{1299,zubavca2022innovative}. Recent IMM-based predictors preserve multiple mode hypotheses and their associated state estimates, while related probabilistic multi-model planners exploit such mode-conditioned information for uncertainty-aware decision-making~\cite{lefkopoulos2020interaction,zubavca2022innovative}. However, this line of work does not, by itself, provide a structured finite-horizon representation of how uncertainty in the current mode propagates through multiple subsequent mode transitions. Even when several mode-conditioned trajectories are available, the dependence of future branches on different posterior-supported current-mode hypotheses may remain implicit. For downstream planning, collapsing this posterior information into a single nominal prediction, either by selecting the most probable mode or by forming a global mixed estimate, obscures the distinction between alternative mode-conditioned evolutions. Conversely, expanding every plausible current mode through all admissible future transitions leads to rapid scenario-tree growth and substantial computational burden~\cite{Chen2022BranchMPC,Fors2022BranchingMPC}. Scenario-based planning methods have therefore investigated scenario selection and compact approximations to improve computational tractability~\cite{ahn2021safe,brudigam2020grid,li2023marc}. The central challenge is thus to transform posterior mode beliefs and mode-conditioned state estimates into a compact finite-horizon scenario representation that preserves the dominant current-mode hypotheses, their admissible multi-step transition paths, and the associated branch-wise dynamic state uncertainty while keeping scenario growth tractable.

To address this challenge, this paper develops posterior-rooted
scenario generation for an EA planner that couples a hybrid Markov
decision process (HMDP) with chance-constrained model predictive
control (MPC)~\cite{li2026hierarchical}. Each SA is modelled as a latent HMDP, while recursive Bayesian inference maintains posterior mode beliefs together with mode-conditioned Gaussian state estimates. Posterior-supported modes form distinct rollout roots, from which admissible mode-transition paths are expanded and branch-conditioned state distributions are propagated. Logical and probability-based pruning, together with a prescribed scenario budget, retains a compact set of dominant branches. The resulting posterior-rooted scenarios are incorporated into an EA HMDP-MPC
planner through chance constraints, allowing candidate decisions to account jointly for current-mode uncertainty, future mode-transition uncertainty, and branch-specific dynamic state
uncertainty. The framework is instantiated in autonomous driving and evaluated in controlled and naturalistic highway interactions.

The main contributions of this paper are summarised as follows:
\begin{itemize}

\item A posterior-rooted scenario representation is developed to carry uncertainty in the current latent SA mode into multi-step prediction. Each posterior-supported mode initialises a distinct rollout with its mode-conditioned Gaussian estimate, preserving the link between current-mode uncertainty, future mode transitions, and dynamic-state uncertainty.

\item The resulting posterior-rooted  scenarios are integrated into the EA HMDP-MPC planner as branch-specific chance constraints. Logical and probability-based pruning bounds the scenario set while retaining distinct mode-conditioned predictions, enabling candidate EA actions to be evaluated against multiple plausible SA evolutions.

\item  The consistency of the inference-prediction-planning
chain, from latent-mode inference through posterior-rooted
scenario prediction to EA decision-making, is validated in a
controlled cut-in scenario and 212 naturalistic highD cut-in
replays with quantitative analyses of mode retention, finite-horizon
scenario coverage, and downstream EA responses.

\end{itemize}
The remainder of this paper is organised as follows.
Section~II presents the general formulation of the proposed
framework. Section~III describes the autonomous-driving implementation and validation. Section~IV concludes the paper.

\section{Problem Formulation}
This section formulates the latent SA HMDP and recursive belief
inference, then develops posterior-rooted scenario rollout and
pruning. It subsequently presents the EA HMDP and a
chance-constrained MPC formulation that incorporates the retained
scenarios into EA decision-making.
\subsection{Latent SA HMDP}

Building on the HMDP formulation in \cite{li2026hierarchical}, each SA is represented by a hybrid model that combines discrete-state evolution with dynamic-state prediction. 
In the previous formulation, future SA motions were generated along possible discrete transition branches. However, in many autonomous-system applications, the current discrete state of an SA is not directly observable from measurements, although it determines both the likely future transitions and the continuous dynamics used for prediction.
To address this issue, the SA model is formulated here as a latent-state HMDP, in which a belief distribution over the current discrete state is maintained and used for posterior-conditioned prediction.

The discrete evolution of each SA is characterised by a state set \(\mathcal{S}^{\mathrm{sa}}\), an action set \(\mathcal{A}^{\mathrm{sa}}\), a state-dependent policy \(\pi^{\mathrm{sa}}\), and a transition rule \(f^{\mathrm{sa}}\). Here, \(\mathcal{S}^{\mathrm{sa}}\) denotes the set of admissible abstract states of an SA, such as manoeuvre stages, task modes, or interaction modes, depending on the application. The set \(\mathcal{A}^{\mathrm{sa}}\) denotes the candidate actions that govern discrete-state evolution. For each state \(m\in\mathcal{S}^{\mathrm{sa}}\), only a subset of actions may be admissible, denoted by
\begin{equation*}
\mathcal{A}^{\mathrm{sa}}_{\mathrm{adm}}(m)\subseteq \mathcal{A}^{\mathrm{sa}} .
\end{equation*}
Actions outside this set are considered physically or logically infeasible.

The policy \(\pi^{\mathrm{sa}}\) specifies the probability of selecting an admissible action conditioned on the current discrete state. For the \(i\)-th SA at time step \(k\),
\begin{equation*}\label{eq:policy}
\mathbb{P}\!\left(a_k^{\mathrm{sa},i}=a \mid s_k^{\mathrm{sa},i}=m\right)
=
\pi^{\mathrm{sa},i}(a\mid m),
\quad
a\in\mathcal{A}^{\mathrm{sa}}_{\mathrm{adm}}(m).
\end{equation*}
Equivalently, \(\pi^{\mathrm{sa},i}(a\mid m)=0\) for any \(a\notin\mathcal{A}^{\mathrm{sa}}_{\mathrm{adm}}(m)\).

Given the current state-action pair, the next discrete state is determined by the transition rule
\begin{equation}\label{eq:sastatetransition}
s_{k+1}^{\mathrm{sa},i}
=
m'
=
f^{\mathrm{sa}}(m,a),
\qquad
m=s_k^{\mathrm{sa},i},\quad
a=a_k^{\mathrm{sa},i},
\end{equation}
where \(m,m'\in\mathcal{S}^{\mathrm{sa}}\) denote the current and next discrete states, respectively.

Since \(m\) is generally not directly observable, the
posterior belief over \(m\) is inferred from noisy measurements of the dynamic state. For the \(i\)-th SA, the observation model is given by
\begin{equation*}\label{eq:observation}
o_k^{i}
=
H_k^{\mathrm{sa},i}\mathbf{x}_k^{i}
+
r_k^{\mathrm{sa},i},
\qquad
r_k^{\mathrm{sa},i}
\sim
\mathcal{N}(0,R_k^{\mathrm{sa},i}),
\end{equation*}
where \(\mathbf{x}_k^{i}\) denotes the dynamic state of the \(i\)-th SA, \(H_k^{\mathrm{sa},i}\) is the observation matrix, and \(r_k^{\mathrm{sa},i}\) is the observation noise with covariance \(R_k^{\mathrm{sa},i}\). The vector \(o_k^i\) denotes the noisy observation of the dynamic state at time step \(k\).

Based on the observation history, the belief over the latent discrete state is defined as
\begin{equation}\label{eq:belief}
b_k^i(m)
=
\mathbb{P}\!\left(
s_k^{\mathrm{sa},i}=m
\mid
o_{1:k}^{i}
\right),
\qquad
m\in\mathcal{S}^{\mathrm{sa}},
\end{equation}
where \(o_{1:k}^{i}\) denotes the observation history up to time step \(k\). This belief represents the posterior probability that the \(i\)-th SA is currently in discrete state \(m\).

For subsequent branch-wise prediction, the posterior weight of a one-step branch \((m,a)\) is defined as
\begin{equation*}\label{eq:branch_weight}
\rho_k^i(m,a)
=
b_k^i(m)\,
\pi^{\mathrm{sa},i}(a\mid m),
\quad
m\in\mathcal{S}^{\mathrm{sa}},\quad
a\in\mathcal{A}^{\mathrm{sa}}_{\mathrm{adm}}(m).
\end{equation*}

Thus, \(\rho_k^i(m,a)\) represents the probability mass associated with the one-step discrete branch that starts from state \(m\) and selects action \(a\). These branch weights are used later to evaluate the probabilities of posterior-rooted rollout paths.

The above quantities characterize the discrete-state part of the posterior model. However, prediction along each posterior-supported branch also requires an initial dynamic state distribution. The belief \(b_k^i(m)\) only specifies the posterior probability of each latent discrete state, and is therefore not sufficient by itself to initialize dynamic prediction. Since the observations are noisy, using a single dynamic state estimate as the common initial condition for all candidate discrete states may discard state-dependent information and lead to inaccurate branch-wise prediction. Instead, the same observation history is interpreted under different candidate discrete states and their associated dynamic models, yielding a separate posterior dynamic state estimate for each candidate state.

Therefore, the current SA dynamic state is represented by a discrete-state-conditioned posterior distribution. Under the Gaussian assumption, we write
\begin{equation}\label{eq:statedistribution}
\mathbf{x}_k^{i,(m)}
\triangleq
\mathbf{x}_k^{i}
\,\big|\,
\left(s_k^{\mathrm{sa},i}=m,\;o_{1:k}^{i}\right)
\sim
\mathcal{N}\!\left(
\mu_k^{i,(m)},\,
P_k^{i,(m)}
\right).
\end{equation}
Here, \(\mathbf{x}_k^{i}\) denotes the dynamic state of the \(i\)-th SA, while \(\mathbf{x}_k^{i,(m)}\) denotes its posterior representation conditioned on the discrete state \(m\). The mean \(\mu_k^{i,(m)}\) and covariance \(P_k^{i,(m)}\) provide the state-specific initial condition and uncertainty for subsequent branch-wise prediction.

Equivalently, the posterior over the hybrid discrete-continuous SA state can be viewed as a Gaussian mixture indexed by the latent discrete state:
\begin{align*}
p\!\left(s_k^{\mathrm{sa},i},\mathbf{x}_k^i\mid o_{1:k}^{i}\right)
=
\sum_{m\in\mathcal{S}^{\mathrm{sa}}}
&b_k^i(m)\,
\mathbf{1}\!\left\{s_k^{\mathrm{sa},i}=m\right\}\nonumber\\
&\mathcal{N}\!\left(
\mathbf{x}_k^i;\,
\mu_k^{i,(m)},\,
P_k^{i,(m)}
\right).  
\end{align*}
This representation shows that each latent discrete state is associated with both a posterior probability and its own dynamic state distribution. Together, these quantities form the posterior root used for subsequent prediction.

For each branch \((m,a)\), the one-step dynamic evolution of the SA is described by the branch-conditioned prediction model

\begin{equation}\label{eq:predictmodel}
\mathbf{x}_{k+1}^{i,(m,a)}
=
A_k^{i,(m,a)}\mathbf{x}_{k}^{i,(m)}
+
\mathbf{d}_k^{i,(m,a)}
+
w_k^{i,(m,a)},
\end{equation}
where \(A_k^{i,(m,a)}\) is the system matrix, 
\(\mathbf{d}_k^{i,(m,a)}\) is a branch-dependent motion
term calculated by the SA prediction model using the
SA's estimated or predicted state and information about
its surroundings, and \(w_k^{i,(m,a)}\) is the process noise and
\(w_k^{i,(m,a)}\sim\mathcal{N}(0,Q_k^{i,(m,a)})\).

According to equation \eqref{eq:statedistribution} and equation \eqref{eq:predictmodel}, given the current discrete state \(m\), the selected action \(a\), and the observation history \(o_{1:k}^{i}\), the predicted dynamic state remains Gaussian:
\begin{equation*}
\begin{aligned}
\mathbf{x}_{k+1}^{i,(m,a)}
\,\big|\,
\bigl(
s_k^{\mathrm{sa},i}=m,\;
&a_k^{\mathrm{sa},i}=a,\;
o_{1:k}^{i}
\bigr)
\\
&\qquad\sim
\mathcal{N}\!\left(
\mu_{k+1}^{i,(m,a)},
P_{k+1}^{i,(m,a)}
\right),
\end{aligned}
\end{equation*}
where
\begin{equation*}
\mu_{k+1}^{i,(m,a)}
=
A_k^{i,(m,a)}\mu_k^{i,(m)}
+
\mathbf{d}_k^{i,(m,a)},
\end{equation*}
and
\begin{equation*}
P_{k+1}^{i,(m,a)}
=
A_k^{i,(m,a)}
P_k^{i,(m)}
\bigl(A_k^{i,(m,a)}\bigr)^{\top}
+
Q_k^{i,(m,a)}.
\end{equation*}
The above one-step Gaussian propagation defines the basic branch-conditioned prediction element. Multi-step posterior-rooted rollout is constructed later by recursively applying this prediction along retained discrete-state paths.

\subsection{Belief inference for latent SA states}

The belief distribution \(b_k^i(m)\) provides the posterior probability of the latent discrete state and serves as the basis for subsequent posterior-rooted prediction. Since new observations become available over time, this belief must be recursively updated at each decision step. A generic Bayesian recursion is used, consisting of a prediction step and a likelihood-based correction step.

For compactness, denote the discrete-state transition kernel by
\begin{equation*}
\mathcal{T}^{\mathrm{sa},i}(m'\mid m,a)
\triangleq
\mathbb{P}\!\left(
s_k^{\mathrm{sa},i}=m'
\mid
s_{k-1}^{\mathrm{sa},i}=m,\,
a_{k-1}^{\mathrm{sa},i}=a
\right).
\end{equation*}
Under the deterministic transition rule in \eqref{eq:sastatetransition}, this kernel reduces to
\begin{equation*}
\mathcal{T}^{\mathrm{sa},i}(m'\mid m,a)
=
\mathbf{1}\!\left\{
m'=f^{\mathrm{sa}}(m,a)
\right\}.
\end{equation*}

Before receiving the observation at time step \(k\), the predictive belief is computed from the previous posterior belief as
\begin{equation*}\label{eq:belief_prediction}
\begin{aligned}
b_{k\mid k-1}^i(m')
&=
\sum_{m\in\mathcal{S}^{\mathrm{sa}}}
\sum_{a\in\mathcal{A}^{\mathrm{sa}}_{\mathrm{adm}}(m)}
\mathcal{T}^{\mathrm{sa},i}(m'\mid m,a)
\\
&\quad \times
\pi^{\mathrm{sa},i}(a\mid m)\,
b_{k-1}^i(m).
\end{aligned}
\end{equation*}
Equivalently, using the branch weight
\(\rho_{k-1}^i(m,a)=b_{k-1}^i(m)\pi^{\mathrm{sa},i}(a\mid m)\), the above prediction can be written as
\begin{equation*}
b_{k\mid k-1}^i(m')
=
\sum_{m\in\mathcal{S}^{\mathrm{sa}}}
\sum_{a\in\mathcal{A}^{\mathrm{sa}}_{\mathrm{adm}}(m)}
\mathcal{T}^{\mathrm{sa},i}(m'\mid m,a)\,
\rho_{k-1}^i(m,a).
\end{equation*}

After the current observation \(o_k^i\) is received, the predictive belief is corrected according to Bayes' rule. Define the mode-conditioned observation likelihood as
\begin{equation*}
\Lambda_k^i(m)
\triangleq
p\!\left(
o_k^i
\mid
s_k^{\mathrm{sa},i}=m,\,
o_{1:k-1}^i
\right).
\end{equation*}
Then, the posterior belief is updated by
\begin{equation*}\label{eq:belief_update}
b_k^i(m)
=
\frac{
\Lambda_k^i(m)\,b_{k\mid k-1}^i(m)
}{
\sum_{\tilde m\in\mathcal{S}^{\mathrm{sa}}}
\Lambda_k^i(\tilde m)\,b_{k\mid k-1}^i(\tilde m)
}.
\end{equation*}
The likelihood \(\Lambda_k^i(m)\) measures how well the current observation agrees with the prediction associated with discrete state \(m\). Its specific computation depends on the chosen dynamic state estimator and observation model.

\subsection{Posterior-rooted multi-path rollout and pruning}

Based on the posterior representation defined above, prediction is initialized from a set of posterior-supported discrete states rather than from a single deterministic root. The posterior root set for the \(i\)-th SA is defined as
\begin{equation}\label{eq:rootset}
\mathcal{R}_k^{i}
=
\left\{
m \in \mathcal{S}^{\mathrm{sa}}
:\;
b_k^{i}(m) \ge \epsilon_r
\right\},
\end{equation}
where \(\epsilon_r\) is a predefined posterior-root threshold. Each retained root \(m\in\mathcal{R}_k^i\) is associated with its own posterior probability \(b_k^i(m)\) and mode-conditioned Gaussian distribution
\[
\mathcal{N}\!\left(\mu_k^{i,(m)},P_k^{i,(m)}\right).
\]

Starting from each retained root, admissible outgoing branches are generated according to \(\mathcal{A}_{\mathrm{adm}}^{\mathrm{sa}}(m)\). For a selected action \(a\in\mathcal{A}_{\mathrm{adm}}^{\mathrm{sa}}(m)\), the next discrete state is determined by \(f^{\mathrm{sa}}(m,a)\), and the corresponding dynamic state is propagated using the branch-conditioned prediction model in equation \eqref{eq:predictmodel}. Repeating this process over the prediction horizon gives a multi-root multi-path representation of future SA evolution.

For each posterior root \(m_0\in\mathcal{R}_k^i\), define a discrete action sequence
\begin{equation*}
\gamma^{a,i}
=
[a_0,a_1,\ldots,a_{H-1}],
\end{equation*}
and the corresponding discrete state sequence
\begin{equation*}
\gamma^{s,i}
=
[m_0,m_1,\ldots,m_H].
\end{equation*}
Under the deterministic transition rule, the sequence satisfies
\begin{equation*}
m_{t+1}=f^{\mathrm{sa}}(m_t,a_t),
\quad
a_t\in\mathcal{A}_{\mathrm{adm}}^{\mathrm{sa}}(m_t),
\quad
t=0,\ldots,H-1.
\end{equation*}
Thus, the state sequence is uniquely determined by the initial root \(m_0\) and the admissible action sequence \(\gamma^{a,i}\).

The resulting discrete path is denoted by
\[
\gamma^i=(\gamma^{s,i},\gamma^{a,i}).
\]
Its probability conditioned on the observation history is given by
\begin{equation}\label{eq:overallpro}
\Pr\!\left(\gamma^{i}\mid o_{1:k}^{i}\right)
=
b_k^{i}(m_0)
\prod_{t=0}^{H-1}
\pi^{\mathrm{sa},i}(a_t\mid m_t).
\end{equation}

Starting from the root-conditioned Gaussian distribution in equation \eqref{eq:statedistribution}, the dynamic state distribution is recursively propagated along each path by repeated application of equation \eqref{eq:predictmodel}. This yields, for each future step \(\tau=1,\ldots,H\), a path-conditioned Gaussian prediction with mean \(\mu_{k+\tau\mid k}^{i,\gamma}\) and covariance \(P_{k+\tau\mid k}^{i,\gamma}\).

The multi-root multi-path rollout provides a structured representation of future SA uncertainty, but the number of candidate paths grows rapidly with the prediction horizon. To maintain tractability, three pruning mechanisms are used: admissibility-based logical pruning, posterior-root pruning, and budgeted path pruning.

Logical pruning is applied during rollout by allowing only actions in \(\mathcal{A}_{\mathrm{adm}}^{\mathrm{sa}}(m_t)\) at each discrete state \(m_t\). Equivalently, inadmissible actions have zero policy probability, i.e.,
\begin{equation}\label{eq:inadmissible_action}
\pi^{\mathrm{sa},i}(a\mid m)=0,
\qquad
a\notin\mathcal{A}_{\mathrm{adm}}^{\mathrm{sa}}(m).
\end{equation}
This prevents the rollout from expanding branches that violate physical or task-dependent constraints.

Posterior-root pruning is performed before multi-step expansion through the root set in equation \eqref{eq:rootset}. Since the current discrete state is latent, only discrete states with sufficiently large posterior belief are retained as rollout roots. Low-probability roots are discarded to reduce the branching complexity at the current decision time, while the retained roots preserve the dominant posterior hypotheses.

Budgeted path pruning is then applied after multi-step rollout to control the number of retained scenarios. For each candidate discrete path \(\gamma^i\), the path probability is evaluated by equation \eqref{eq:overallpro}. Paths with probability smaller than a threshold \(\epsilon_o\) are removed:
\begin{equation}\label{eq:pathprob_threshold}
\Pr\!\left(\gamma^{i} \mid o_{1:k}^{i}\right)
\ge
\epsilon_o .
\end{equation}
The remaining paths are ranked in descending order of path probability, and only the most significant paths are retained under a prescribed scenario budget \(N_{\max}\).

The final retained scenario set for the \(i\)-th SA is denoted by \(\Gamma_k^i\). Each scenario \(\eta\in\Gamma_k^i\) corresponds to one retained path and contains the posterior root, the discrete state-action sequence, the path probability, and the path-conditioned Gaussian predictions
\(
\left\{
\mu_{k+\tau\mid k}^{i,\eta},
P_{k+\tau\mid k}^{i,\eta}
\right\}_{\tau=1}^{H}.
\)
Thus, \(\Gamma_k^i\) provides a compact probabilistic representation of future SA evolution, preserving the dominant discrete hypotheses and their associated dynamic state uncertainty for downstream decision-making.

\subsection{EA HMDP model}

Following \cite{li2026hierarchical}, the EA is modelled as an
HMDP whose discrete state
\(s_k^{\mathrm{ea}}\in\mathcal{S}^{\mathrm{ea}}\) represents
high-level decision modes and whose dynamic state
\(\mathbf{x}_k^{\mathrm{ea}}\) describes the corresponding
physical evolution. Over a prediction horizon \(H\), candidate
EA evolutions satisfy
\begin{align}
s_{k+\tau+1|k}^{\mathrm{ea}}
&=
f^{\mathrm{ea}}\!\left(
s_{k+\tau|k}^{\mathrm{ea}},
a_{k+\tau|k}^{\mathrm{ea}}
\right), \label{eq:eapred_discrete}\\
\mathbf{x}_{k+\tau+1|k}^{\mathrm{ea}}
&=
g^{\mathrm{ea}}\!\left(
\mathbf{x}_{k+\tau|k}^{\mathrm{ea}},
s_{k+\tau|k}^{\mathrm{ea}},
a_{k+\tau|k}^{\mathrm{ea}}
\right), \label{eq:eapred_continuous}\\
a_{k+\tau|k}^{\mathrm{ea}}
&\in
\mathcal{A}_{\mathrm{adm}}^{\mathrm{ea}}
\!\left(s_{k+\tau|k}^{\mathrm{ea}}\right),
\quad
\tau=0,\ldots,H-1, \label{eq:eapred_action}
\end{align}
where $f^{\mathrm{ea}}$ and $g^{\mathrm{ea}}$ denote the EA
discrete-mode transition and physical dynamics, respectively, and $\mathcal{A}_{\mathrm{adm}}^{\mathrm{ea}}(\cdot)$ excludes physically or logically infeasible actions. This EA HMDP generates candidate ego evolutions over the prediction horizon. Their interaction feasibility with the uncertain SA evolutions is evaluated through the scenario-induced chance constraints introduced in the next subsection.

\subsection{Chance-constrained MPC formulation}

Using the retained scenario set \(\Gamma_k^i\) defined above, the interaction between the EA candidate evolution and the uncertain SA evolution is modelled probabilistically. For the \(i\)-th SA under scenario \(\eta\in\Gamma_k^i\), the predicted stochastic dynamic state at prediction step \(\tau\) is denoted by
\begin{equation*}\label{eq:scenario_gaussian}
\tilde{\mathbf{x}}_{k+\tau|k}^{\mathrm{sa},i,\eta}
\sim
\mathcal{N}\!\left(
\mu_{k+\tau|k}^{i,\eta},
P_{k+\tau|k}^{i,\eta}
\right).
\end{equation*}
The quantities \(\mu_{k+\tau|k}^{i,\eta}\) and \(P_{k+\tau|k}^{i,\eta}\) are the path-conditioned mean and covariance associated with scenario \(\eta\).

The interaction safety requirement between the EA candidate state and the retained SA scenario \(\eta\in\Gamma_k^i\) is expressed as
\begin{equation}\label{eq:cc_general}
\mathbb{P}\!\left(
h\!\left(
\mathbf{x}_{k+\tau|k}^{\mathrm{ea}},
\tilde{\mathbf{x}}_{k+\tau|k}^{\mathrm{sa},i,\eta}
\right)
\ge 0
\right)
\ge
1-\epsilon ,
\end{equation}
where \(h(\cdot)\) encodes an application-specific safety function, and \(\epsilon\) denotes the allowable risk level. The constraint is imposed for all relevant SAs, retained scenarios, and prediction steps.

For tractability, the safety function is assumed to be affine, or conservatively approximated by an affine function, with respect to the stochastic SA state:
\begin{equation}\label{eq:affine_h}
h\!\left(
\mathbf{x}_{k+\tau|k}^{\mathrm{ea}},
\tilde{\mathbf{x}}_{k+\tau|k}^{\mathrm{sa},i,\eta}
\right)
=
(c^{\mathrm{ea}})^\top
\mathbf{x}_{k+\tau|k}^{\mathrm{ea}}
+
(c^{\mathrm{sa}})^\top
\tilde{\mathbf{x}}_{k+\tau|k}^{\mathrm{sa},i,\eta}
+
c,
\end{equation}
where \(c^{\mathrm{ea}}\), \(c^{\mathrm{sa}}\), and \(c\) are application-dependent coefficients.

Since \(\tilde{\mathbf{x}}_{k+\tau|k}^{\mathrm{sa},i,\eta}\) is Gaussian and equation \eqref{eq:affine_h} is affine in this stochastic variable, the scalar safety function is also Gaussian. Therefore, the chance constraint in equation \eqref{eq:cc_general} can be reformulated as the deterministic inequality \cite{calafiore2006distributionally}
\begin{equation}\label{eq:cc_det}
\begin{aligned}
(c^{\mathrm{ea}})^\top
\mathbf{x}_{k+\tau|k}^{\mathrm{ea}}
&+
(c^{\mathrm{sa}})^\top
\mu_{k+\tau|k}^{i,\eta}
+
c
\\
&\qquad\ge
\Phi^{-1}(1-\epsilon)
\sqrt{
(c^{\mathrm{sa}})^\top
P_{k+\tau|k}^{i,\eta}
c^{\mathrm{sa}}
},
\end{aligned}
\end{equation}
where \(\Phi^{-1}(\cdot)\) denotes the inverse cumulative distribution function of the standard Gaussian distribution. The deterministic inequalities in equation \eqref{eq:cc_det} form the scenario-induced safety constraints of the EA MPC problem.


At each decision time, the EA solves a finite-horizon optimisation problem over the action sequence
\(
\left\{
a_{k+\tau|k}^{\mathrm{ea}}
\right\}_{\tau=0}^{H-1}.
\)

The finite-horizon objective is defined as
\begin{equation*}\label{eq:mpc_objective}
\begin{aligned}
J_k^{\mathrm{ea}}
=
&\sum_{\tau=0}^{H-1}
\ell_{\mathrm{ea}}\!\left(
s_{k+\tau|k}^{\mathrm{ea}},
\mathbf{x}_{k+\tau|k}^{\mathrm{ea}},
a_{k+\tau|k}^{\mathrm{ea}}
\right),
\end{aligned}
\end{equation*}
where \(\ell_{\mathrm{ea}}(\cdot)\) is the stage cost, which can encode manoeuvre preference, task progress, control effort, or other application-dependent objectives.

In addition to the EA HMDP prediction constraints, the EA dynamic state is required to satisfy basic physical or task-dependent constraints:
\begin{equation}\label{eq:ea_state_constraint}
\mathbf{x}_{k+\tau|k}^{\mathrm{ea}}
\in
\mathcal{X}^{\mathrm{ea}},
\qquad
\tau=0,\ldots,H.
\end{equation}

Therefore, the chance-constrained MPC problem is formulated as
\begin{equation*}
\begin{aligned}
\min_{\{a_{k+\tau|k}^{\mathrm{ea}}\}_{\tau=0}^{H-1}}
\quad&
J_k^{\mathrm{ea}}
\\
\mathrm{s.t.}\quad&
\eqref{eq:eapred_discrete}\text{-}
\eqref{eq:eapred_action},
\quad
\eqref{eq:cc_det},
\quad
\eqref{eq:ea_state_constraint}.
\end{aligned}
\end{equation*}

The EA HMDP in \eqref{eq:eapred_discrete}-\eqref{eq:eapred_action}
defines admissible EA action sequences and their predicted states,
while MPC selects among them subject to the chance constraints in
\eqref{eq:cc_det}. These constraints use posterior-rooted SA scenarios, allowing uncertainty in the current SA mode, future mode transitions, and branch-conditioned states to inform EA decisions. 

\section{Autonomous-Driving Implementation and Validation} \label{IV}

To instantiate the general framework, we consider an autonomous-driving setting in which the SAs and EA correspond to surrounding vehicles (SVs) and the ego vehicle (EV), respectively. For each SV, an interacting multiple model (IMM) estimator infers the posterior manoeuvre-mode beliefs and the associated mode-conditioned state distributions from noisy measurements. These posterior quantities initialize a finite-horizon multi-path rollout, from which pruning retains a compact set of plausible SV evolutions. The retained scenarios are then incorporated into the EV HMDP-MPC planner through chance constraints, thereby linking latent-mode inference directly to safety-aware decision-making. The complete inference–prediction–planning pipeline is first examined in a controlled cut-in interaction and subsequently evaluated over 212 naturalistic highD~\cite{highDdataset} cut-in replays.

\subsection{SV implementation: latent HMDP and IMM-based belief inference}
\subsubsection{Discrete manoeuvre states and actions}

Following the previously introduced HMDP framework, the manoeuvre evolution of an SV is modelled by a hybrid representation, in which the discrete state captures the high-level lateral manoeuvre stage, while the dynamic state describes the associated kinematic evolution. 

For the discrete layer, the state set of the SV is defined as
\begin{equation*}
\mathcal{S}^{\mathrm{SV}}=\{K,L,R,RL,RR\},
\end{equation*}
where \(K\) denotes lane keeping, and \(L\) and \(R\) denote the execution of left and right lane change manoeuvres, respectively. \(RL\) and \(RR\) denote the return-to-left and return-to-right states, respectively, where the suffix indicates the direction of the return motion. These states correspond to manoeuvre-abort processes in which the SV moves back to its original lane.

\begin{figure}[htbp]
   \captionsetup{font=footnotesize}
    \centering
    \includegraphics[width=0.5\textwidth]{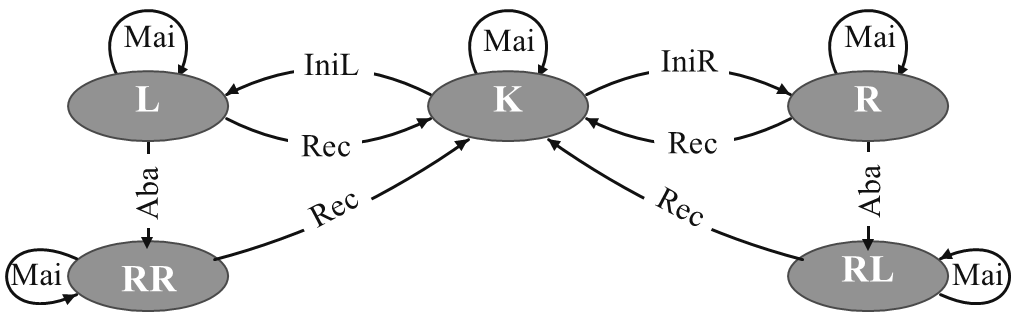}
    \caption{Discrete state-transition structure of the SV MDP}
    \label{fig:transition}
\end{figure}

To govern the evolution among these discrete states, the action set is defined as
\begin{equation*}
\mathcal{A}^{\mathrm{SV}}=\{Rec, IniL, IniR, Aba, Mai\},
\end{equation*}
where \(IniL\), \(IniR\), \(Mai\), \(Aba\), and \(Rec\) initiate a left lane change, initiate a right lane change, maintain the current manoeuvre, transfer an ongoing lane change to the corresponding return state, and restore lane keeping after a completed or aborted manoeuvre, respectively. The admissible transitions are illustrated in Fig.~\ref{fig:transition}.

\begin{remark}
The SV discrete modes represent only lateral manoeuvre stages. Longitudinal behaviour is modelled probabilistically in the continuous domain through the acceleration state, since acceleration varies smoothly with surrounding traffic and is not naturally represented by coarse acceleration, cruising, and deceleration labels. This differs from the EV decision layer, where longitudinal modes are controllable high-level choices rather than latent descriptions of observed SV motion.
\end{remark}

\subsubsection{Mode-dependent dynamics}

The discrete manoeuvre mode determines the reference inputs used to propagate the dynamic state of the SV. The extended state is defined as
\begin{equation}\label{eq:extendedstates}
\mathbf{x}_k =
[x_k,\; y_k,\; v_{x,k},\; v_{y,k},\; a_k]^\top,
\end{equation}
where $x_k$ and $y_k$ are the longitudinal and lateral positions, $v_{x,k}$ and $v_{y,k}$ are the corresponding velocities, and $a_k$ is the longitudinal acceleration. For each manoeuvre mode $m\in\mathcal{S}^{\mathrm{SV}}$, the state components evolve according to
\begin{equation}\label{eq:sv_component_dynamics}
\begin{aligned}
x_{k+1}
&= x_k + v_{x,k}\Delta t
+ \tfrac{1}{2}a_k\Delta t^2,\\
y_{k+1}
&= y_k + v_{y,k}\Delta t,\\
v_{x,k+1}
&= v_{x,k} + a_k\Delta t,\\
v_{y,k+1}
&= \rho_y^{(m)}v_{y,k}
+ \bigl(1-\rho_y^{(m)}\bigr)
v_{\mathrm{ref},k}^{(m)}
+ w_{v,k}^{(m)},\\
a_{k+1}
&= \rho_a^{(m)}a_k
+ \bigl(1-\rho_a^{(m)}\bigr)
a_{\mathrm{ref},k}^{(m)}
+ w_{a,k}^{(m)},
\end{aligned}
\end{equation}
where $\Delta t$ denotes the SV state-update interval,
$\rho_y^{(m)}=\exp(-\Delta t/\tau_y^{(m)})$
and
$\rho_a^{(m)}=\exp(-\Delta t/\tau_a^{(m)})$.
The process-noise terms account for deviations between the assumed model and the measured vehicle motion.

In the lane-keeping mode $K$,
$v_{\mathrm{ref},k}^{(K)}=0$, and the longitudinal reference
$a_{\mathrm{ref},k}^{K}$ is generated by a saturated Intelligent Driver Model (IDM)~\cite{treiber2000congested}. For a lane-change mode $m\in\{L,R\}$, the lateral reference is constructed from the normalized progress between the home- and target-lane centres:
\begin{equation}\label{eq:sv_lateral_reference}
\begin{aligned}
\Delta y^{(m)}
&= y_{\mathrm{t}}^{(m)}-y_{\mathrm{h}},\\
z_k^{(m)}
&= \operatorname{clip}\!\left(
\frac{y_k-y_{\mathrm{h}}}{\Delta y^{(m)}},
0,1\right),\\
s(z)
&= 10z^3-15z^4+6z^5,\\
v_{\mathrm{ref},k}^{(m)}
&= \frac{\Delta y^{(m)}}{T_{\mathrm{lc}}^{(m)}}
s'\!\left(z_k^{(m)}\right),
\qquad m\in\{L,R\},
\end{aligned}
\end{equation}
where \(\mathrm{clip}(\cdot,0,1)\) constrains the value to the interval \([0,1]\), and $T_{\mathrm{lc}}^{(m)}$ is the nominal lane-transition duration. 

For the return modes $RL$ and $RR$, a saturated return reference drives the SV toward its home-lane center.
During a lane change, the longitudinal reference shifts progressively from the current-lane car-following tendency
$a_{\mathrm{ref},k}^{K}$ to a target-lane tendency $ a_{\mathrm{ref},k}^{T}$ constructed from the front and rear traffic in the target lane:
\begin{equation}\label{eq:target_lane_tendency}
\begin{aligned}
\alpha_k
&= \frac{g_{\mathrm{r},k}}
{g_{\mathrm{f},k}+g_{\mathrm{r},k}}, \qquad
v_k^*= \alpha_k v_{\mathrm{f},k}
+(1-\alpha_k)v_{\mathrm{r},k},\\
a_{\mathrm{ref},k}^{T}
&= \operatorname{sat}\!\left(
\frac{v_k^*-v_{x,k}}{\tau_v},
a_{\min},a_{\max}\right),
\end{aligned}
\end{equation}
where $v_{\mathrm{f},k}$ and $v_{\mathrm{r},k}$ denote the longitudinal speeds of the front and rear vehicles in the target lane, respectively, while $g_{\mathrm{f},k}$ and $g_{\mathrm{r},k}$ denote their longitudinal gaps relative to the SV. The weighting \(
\alpha_k\) in equation~\eqref{eq:target_lane_tendency} is equivalent to normalized inverse-gap weighting, such that the closer target-lane vehicle has a greater influence on the weighted target speed $v_k^*$. The parameter $\tau_v$ is the longitudinal velocity-adjustment time constant.

For $m\in\{L,R\}$, let
$\lambda_k^{(m)}=s(z_k^{(m)})$. Then,
\begin{equation}\label{eq:sv_longitudinal_reference}
a_{\mathrm{ref},k}^{(m)}
=
\bigl(1-\lambda_k^{(m)}\bigr)
a_{\mathrm{ref},k}^{K}
+
\lambda_k^{(m)}
a_{\mathrm{ref},k}^{T}.
\end{equation}
For $m\in\{K,RL,RR\}$,
$a_{\mathrm{ref},k}^{(m)}=a_{\mathrm{ref},k}^{K}$.
This progress-dependent blending avoids an abrupt longitudinal-model switch as the SV moves between lanes.

The resulting mode-conditioned model can be written in the linear-Gaussian form
{\begin{equation}\label{eq:predictionsv}
\mathbf{x}_{k+1}^{(m)}
=
F^{(m)}\mathbf{x}_{k}^{(m)}
+
\mathbf{d}_k^{(m)}
+
G w_k^{(m)},
\end{equation}
where \(w_k^{(m)}
=
\begin{bmatrix}
w_{v,k}^{(m)} 
w_{a,k}^{(m)}
\end{bmatrix}^{\!\top}
\sim
\mathcal{N}\!\left(0,Q_k^{(m)}\right).\)
The model in equation~\eqref{eq:predictionsv} is used by the IMM to propagate the mode-conditioned state means and covariances. The complete IDM expression, return-mode reference, and system matrices are provided in Section~S1 of the supplementary material.

\subsubsection{IMM-based latent-mode belief update}

For the $i$-th SV, the IMM recursively estimates the posterior belief over the latent manoeuvre modes in
$\mathcal{S}^{\mathrm{SV}}$, together with the corresponding mode-conditioned state distributions. Each candidate mode $m$ is represented by a belief $b_k^i(m)$, a state mean $\mu_k^{i,m}$, and a covariance $P_k^{i,m}$. The mode-transition probabilities are collected in
\begin{equation*}
\Pi^i=[p_{mm'}^i],
\qquad
p_{mm'}^i
=
P(s_k^i=m'\mid s_{k-1}^i=m),
\end{equation*}
where $\Pi^i$ characterizes the transition tendencies among the admissible manoeuvre modes illustrated in Fig.~\ref{fig:transition}.

Before incorporating the current observation, the predictive probability of mode $m'$ is
\begin{equation}\label{eq:imm_predictive_weight}
c_{k-1}^{i,m'}
=
\sum_{m\in\mathcal{S}^{\mathrm{SV}}}
p_{mm'}^i b_{k-1}^i(m).
\end{equation}
The previous mode-conditioned estimates are mixed according to these transition probabilities and subsequently propagated using the mode-dependent model in equation~\eqref{eq:predictionsv}, yielding the predicted mean
$\mu_{k\mid k-1}^{i,m'}$ and covariance
$P_{k\mid k-1}^{i,m'}$.

Given the observation $o_k^i$, the innovation and its covariance under mode $m'$ are
\begin{align}
\nu_k^{i,m'}
&=
o_k^i
-
H_k^i\mu_{k\mid k-1}^{i,m'},
\label{eq:updateIMMo}\\
S_k^{i,m'}
&=
H_k^iP_{k\mid k-1}^{i,m'}
\bigl(H_k^i\bigr)^\top
+
R_k^i,
\label{eq:updateIMMR}
\end{align}
where $H_k^i$ is the observation matrix and $R_k^i$ is the observation-noise covariance. The corresponding Kalman correction is
\begin{align*}
K_k^{i,m'}
&=
P_{k\mid k-1}^{i,m'}
\bigl(H_k^i\bigr)^\top
\bigl(S_k^{i,m'}\bigr)^{-1},\\
\mu_k^{i,m'}
&=
\mu_{k\mid k-1}^{i,m'}
+
K_k^{i,m'}\nu_k^{i,m'},\\
P_k^{i,m'}
&=
\left(I-K_k^{i,m'}H_k^i\right)
P_{k\mid k-1}^{i,m'}.
\end{align*}

The mode-conditioned observation likelihood is evaluated as
\begin{equation}\label{eq:imm_likelihood}
\Lambda_k^{i,m'}
=
\mathcal{N}\!\left(
\nu_k^{i,m'};\,
0,\,
S_k^{i,m'}
\right),
\end{equation}
and the posterior mode belief is updated by
\begin{equation}\label{eq:imm_belief_update}
b_k^i(m')
=
\frac{
\Lambda_k^{i,m'}c_{k-1}^{i,m'}
}{
\displaystyle
\sum_{\tilde m\in\mathcal{S}^{\mathrm{SV}}}
\Lambda_k^{i,\tilde m}c_{k-1}^{i,\tilde m}
}.
\end{equation}
Equation~\eqref{eq:imm_belief_update} instantiates the generic Bayesian update in Section~II-B, where
$c_{k-1}^{i,m'}$ is the predictive mode belief and
$\Lambda_k^{i,m'}$ measures the consistency between the observation and the mode-conditioned prediction. The same recursion applies when the observation model is augmented by the least-squares pseudo-observation introduced below. The complete interaction, prediction, and likelihood expressions are provided in Section~S2 of the supplementary material.

\subsubsection{Least-squares pseudo-observation}

In the extended-state model in equation~\eqref{eq:extendedstates}, the longitudinal acceleration is a latent variable that cannot be measured directly. Inferring it only through position and velocity measurements may delay mode discrimination, particularly when competing manoeuvre modes differ mainly in their longitudinal acceleration tendencies. A least-squares (LS) pseudo-observation is therefore constructed from a short history of longitudinal velocity measurements to provide additional information about the acceleration state.

For the $i$-th SV, an affine model is fitted to the most recent $M$ observed longitudinal speeds:
\begin{equation*}
\left(
\widehat{\beta}_{0,k}^i,
\widehat{\beta}_{1,k}^i
\right)
=
\arg\min_{\beta_0,\beta_1}
\sum_{\ell=k-M+1}^{k}
\left(
v_{x,\ell}^{i,\mathrm{obs}}
-\beta_0-\beta_1t_\ell
\right)^2.
\end{equation*}
Since the slope of longitudinal velocity with respect to time represents acceleration, the pseudo-observation is defined as
\begin{equation*}
a_{k,\mathrm{obs}}^i
=
\widehat{\beta}_{1,k}^i.
\end{equation*}
A residual-based variance
$(\sigma_{a,\mathrm{obs}}^i)_k^2$
is estimated from the same fitting window. To avoid overconfident weighting of the pseudo-observation, the effective acceleration-observation variance is defined as
\begin{equation*}
r_{a,k}^i
=
\max\!\left\{
r_{a,\min},
\kappa_a
\bigl(\sigma_{a,\mathrm{obs}}^i\bigr)_k^2
\right\},
\end{equation*}
where $r_{a,\min}>0$ is a variance lower bound and
$\kappa_a\geq 1$ is an inflation factor.

The observation vector, observation matrix, and observation-noise covariance are then augmented as
\begin{equation*}
\tilde{o}_k^i
=
\begin{bmatrix}
o_k^i\\
a_{k,\mathrm{obs}}^i
\end{bmatrix},
\quad
\tilde{H}_k^i
=
\begin{bmatrix}
H_k^i\\
e_a^\top
\end{bmatrix},
\quad
\tilde{R}_k^i
=
\operatorname{blkdiag}
\left(
R_k^i,r_{a,k}^i
\right),
\end{equation*}
where
\(
e_a^\top
=
[0,\;0,\;0,\;0,\;1].
\)
Thus, the pseudo-observation directly provides measurement information for the acceleration state. In the IMM update,
$o_k^i$, $H_k^i$, and $R_k^i$ are replaced by
$\tilde{o}_k^i$, $\tilde{H}_k^i$, and $\tilde{R}_k^i$, respectively. The augmentation is activated only when at least three valid velocity samples are available; otherwise, the original observation model is retained. The closed-form LS expressions and implementation parameters are provided in Section~S3 of the supplementary material.

\subsection{Posterior-rooted scenario generation for downstream planning}

The IMM provides the current posterior mode belief $b_k^i(m)$ together with the corresponding mode-conditioned state mean and covariance $(\mu_k^{i,m},P_k^{i,m})$. These posterior quantities characterize the current SA uncertainty but do not by themselves provide the finite-horizon scenarios required for downstream planning. A posterior-root set is therefore constructed according to equation~\eqref{eq:rootset}, where each retained root $m$ carries its posterior probability $b_k^i(m)$ and mode-conditioned Gaussian distribution
$\mathcal{N}(\mu_k^{i,m},P_k^{i,m})$.

Starting from each retained root, future mode paths and their associated dynamic state distributions are propagated over the prediction horizon using the mode-dependent model in equation~\eqref{eq:predictionsv}. Logically inadmissible transitions are excluded during path expansion, and low-probability paths are subsequently removed according to equations~\eqref{eq:inadmissible_action} and~\eqref{eq:pathprob_threshold}. The remaining paths are ranked by probability, and only the most significant scenarios are retained under the prescribed scenario budget.

\subsection{EV HMDP model}
The EV HMDP follows the formulation in
\cite{li2026hierarchical} and is briefly summarised below to define the EV states, actions, and prediction model used in the subsequent planning problem.

The EV discrete state is defined by its lateral lane index and longitudinal manoeuvre mode:
\begin{equation}\label{eq:evs}
s_k^{\mathrm{ev}}
=
\bigl(s_k^{\mathrm{lat}},\,s_k^{\mathrm{long}}\bigr)
\in
\mathcal{L}\times\mathcal{V},
\end{equation}
where \(\mathcal{L}=\{1,2,\ldots,n_\ell\}\) denotes the set of lane indices, and \(\mathcal{V}=\{-1,0,1\}\) denotes the longitudinal manoeuvre-mode set. The values \(-1\), \(0\), and \(1\) correspond to deceleration, cruising, and acceleration, respectively. The symbol $\times$ denotes the Cartesian product.

The EV action is defined as
\begin{equation}
a_k^{\mathrm{ev}}
=
\bigl(a_k^{\mathrm{lat}},\,a_k^{\mathrm{long}}\bigr)
\in
\mathcal{U}^{\mathrm{lat}}\times\mathcal{U}^{\mathrm{long}},
\end{equation}
where \(
\mathcal{U}^{\mathrm{lat}}
=
\mathcal{U}^{\mathrm{long}}
=
\{-1,0,1\}\), \(a_k^{\mathrm{lat}}=-1,0,1\) denotes left lane change, lane keeping, and right lane change, respectively, while \(a_k^{\mathrm{long}}=-1,0,1\) denotes speed down, keep, and speed up, respectively.

The admissible actions satisfy
\begin{equation}\label{eq:evss}
\begin{aligned}
s_{k+1}^{\mathrm{lat}}
=
s_k^{\mathrm{lat}}+a_k^{\mathrm{lat}}
\in\mathcal{L},\ \
s_{k+1}^{\mathrm{long}}
=
s_k^{\mathrm{long}}+a_k^{\mathrm{long}}
\in\mathcal{V},
\end{aligned}
\end{equation}
thereby excluding actions that violate the road boundaries or the
admissible longitudinal manoeuvre set.

For high-level prediction, the EV dynamic state is
\begin{equation*}
\mathbf{x}_k^{\mathrm{ev}}
=
\bigl[
p_{x,k}^{\mathrm{ev}},
p_{y,k}^{\mathrm{ev}},
v_{x,k}^{\mathrm{ev}}
\bigr]^\top .
\end{equation*}
Given the high-level sampling period \(T_h\), its
evolution is written as
\begin{equation}\label{eq:evdynamicimm}
\mathbf{x}_{k+1|k}^{\mathrm{ev}}
=
A^{\mathrm{ev}}\mathbf{x}_{k|k}^{\mathrm{ev}}
+
b^{\mathrm{ev}}
\bigl(a_k^{\mathrm{lat}},s_{k+1}^{\mathrm{long}}\bigr),
\end{equation}
where \(b^{\mathrm{ev}}(\cdot)\) incorporates the longitudinal motion associated with the selected acceleration mode and the lateral displacement generated by the fifth-order lane-change profile. The resulting EV trajectories are evaluated against the retained
posterior-rooted SV scenarios in the downstream MPC problem.

\subsection{Chance-constrained MPC implementation}

The retained posterior-rooted SV scenarios are incorporated into the EV planner through longitudinal safety constraints. At prediction step \(\tau\), a constraint is activated only for a retained SV scenario \(\eta\) whose predicted lane is the same as the EV's intended lane. For the \(i\)-th SV under scenario \(\eta\), define the relative longitudinal mean and variance as
\begin{align*}
\mu_{\Delta,k+\tau|k}^{i,\eta}
&=
p_{x,k+\tau|k}^{\mathrm{ev}}
-
\bar{p}_{x,k+\tau|k}^{\mathrm{sv},i,\eta},
\\
\left(
\sigma_{\Delta,k+\tau|k}^{i,\eta}
\right)^2
&=
\left[
P_{k+\tau|k}^{i,\eta}
\right]_{p_x,p_x},
\end{align*}
where \(\bar{p}_{x,k+\tau|k}^{\mathrm{sv},i,\eta}\) is the predicted mean longitudinal position of the SV, and \([P_{k+\tau|k}^{i,\eta}]_{p_x,p_x}\) denotes the longitudinal-position variance. Since the EV prediction is deterministic in the high-level planner, the relative-distance variance is determined by the SV prediction uncertainty.

The deterministic form of the chance constraint depends on the predicted longitudinal ordering. If the EV is ahead of the SV, i.e., \(\mu_{\Delta,k+\tau|k}^{i,\eta}\ge 0\), the rear-side safety requirement is imposed as
\begin{equation}
\mu_{\Delta,k+\tau|k}^{i,\eta}
\ge
D_{\mathrm{rear},k}^{i}
+
z_{\epsilon}
\sigma_{\Delta,k+\tau|k}^{i,\eta}
-
\xi_{\mathrm{rear},k+\tau|k}^{i,\eta}.
\label{eq:ev_ahead_soft}
\end{equation}
If the EV is behind the SV, i.e., \(\mu_{\Delta,k+\tau|k}^{i,\eta}<0\), the front-side safety requirement is imposed as
\begin{equation}
-\mu_{\Delta,k+\tau|k}^{i,\eta}
\ge
D_{\mathrm{front},k}^{i}
+
z_{\epsilon}
\sigma_{\Delta,k+\tau|k}^{i,\eta}
-
\xi_{\mathrm{front},k+\tau|k}^{i,\eta},
\label{eq:ev_behind_soft}
\end{equation}
where \(z_{\epsilon}=\Phi^{-1}(1-\epsilon)\), and \(D_{\mathrm{front},k}^{i}\) and \(D_{\mathrm{rear},k}^{i}\) denote the IDM-based required distances for the front-following and rear-following cases, respectively.
The slack variables \(\xi_{\mathrm{rear},k+\tau|k}^{i,\eta}, \xi_{\mathrm{front}, k+\tau|k}^{i,\eta} \) are introduced to avoid infeasibility when the retained SV scenarios contain abrupt cut-in or close-gap behaviours. To prevent excessive relaxation, they are bounded by the difference between the probabilistic IDM-based requirement and a prescribed hard safety lower bound:
\begin{align}
0 \le \xi_{\mathrm{rear},k+\tau|k}^{i,\eta}
&\le
\left[
D_{\mathrm{rear},k}^{i}
+
z_{\epsilon}
\sigma_{\Delta,k+\tau|k}^{i,\eta}
-
D_{\mathrm{rear}}^{\min}
\right]_+,
\\
0 \le \xi_{\mathrm{front},k+\tau|k}^{i,\eta}
&\le
\left[
D_{\mathrm{front},k}^{i}
+
z_{\epsilon}
\sigma_{\Delta,k+\tau|k}^{i,\eta}
-
D_{\mathrm{front}}^{\min}
\right]_+,\label{eq:safety_slack_bounds}
\end{align}
where \([r]_+=\max(r,0)\). Therefore, the relaxation can reduce the desired IDM-based car-following margin, but it cannot relax the constraint below the hard safety lower bound. The slack variables are penalized in the MPC objective with a large weight, so that they are used only when necessary to preserve feasibility.
The objective function combines a categorical
manoeuvre-preference cost with a safety-relaxation penalty.
At decision time \(k\), the EV planner minimizes
\begin{align}
J_k^{\mathrm{ev}}
=
&\sum_{\tau=0}^{H-1}
c\!\left(
a_{k+\tau|k}^{\mathrm{lat}},
s_{k+\tau+1|k}^{\mathrm{long}}
\right)
\nonumber\\
&+
\rho
\sum_{\tau=1}^{H}
\sum_{i=1}^{N_{\mathrm{sv}}}
\sum_{\eta\in\Gamma_k^i}
\left(
\xi_{\mathrm{front},k+\tau|k}^{i,\eta}
+
\xi_{\mathrm{rear},k+\tau|k}^{i,\eta}
\right),
\label{eq:cost_coupledimm}
\end{align}
subject to the EV HMDP constraints in
equations~\eqref{eq:evs}-\eqref{eq:evss},
the EV prediction dynamics in
equation~\eqref{eq:evdynamicimm},
and the scenario-induced safety constraints in
equations~\eqref{eq:ev_ahead_soft}-\eqref{eq:safety_slack_bounds}
for all active retained scenarios.

The cost function
\(c:\mathcal{U}^{\mathrm{lat}}\times\mathcal{V}
\rightarrow\mathbb{R}_{\geq 0}\)
is a categorical lookup table whose entries \(c_{m,n}\), with
\(m\in\{\mathrm{dec},\mathrm{cru},\mathrm{acc}\}\) and
\(n\in\{\mathrm{left},\mathrm{keep},\mathrm{right}\}\), assign an independent preference cost to each of the nine
lateral-longitudinal manoeuvre combinations. Smaller costs are assigned to smoother and more conservative behaviours, such as lane keeping with cruising, while larger costs are assigned to more aggressive or less comfortable combinations. The weight \(\rho\gg1\) penalizes safety relaxation.

\subsection{Case 1: Closed-loop verification of mode belief, acceleration estimation, and decision response}

\subsubsection{Scenario Description}

A two-lane highway scenario is constructed to verify the proposed framework in a closed-loop setting. The scenario involves an EV and one SV, denoted as SV1. SV1 is selected as the target vehicle for IMM-based latent-mode belief inference and longitudinal acceleration estimation, while the EV performs downstream decision-making using the retained posterior-rooted predictions generated from the inferred SV1 states. SV1 performs a lane-change manoeuvre from Lane~1 to Lane~2, starting at $14.10~\mathrm{s}$ and completing at $19.05~\mathrm{s}$. This manoeuvre creates a potential cut-in interaction with the EV.

\subsubsection{Key Parameters}

In Case~1, the EV is initialized in Lane~2 with 
$(x_0,y_0,v_0)=(10~\mathrm{m},0~\mathrm{m},25~\mathrm{m/s})$, 
whereas SV1 is initialized in Lane~1 with 
$(x_0,y_0,v_0)=(0~\mathrm{m},4~\mathrm{m},30~\mathrm{m/s})$. 
The main simulation, inference, pruning, and decision-making parameters are summarised in Table~\ref{tab:case1_parameters}.

\begin{table}[ht]
\centering
\captionsetup{font=footnotesize, skip=6pt}
\caption{Main parameters used in Case~1}
\label{tab:case1_parameters}
\setlength{\tabcolsep}{5pt}
\begin{tabular}{lll}
\toprule
\textbf{Symbol} & \textbf{Description} & \textbf{Value} \\
\midrule
$T_{\mathrm{sim}}$ & Simulation duration & $40~\mathrm{s}$ \\
$T_l$ & Low-level sampling period & $0.15~\mathrm{s}$ \\
$T_h$ & High-level decision update period & $0.6~\mathrm{s}$ \\
$H$ & High-level prediction horizon & $3$ steps $(1.8~\mathrm{s})$ \\
$w_{\mathrm{lane}}$ & Lane width & $4~\mathrm{m}$ \\
$M$ & LS window length & $8$ \\
$\epsilon_r$ & Posterior-root threshold & $0.10$ \\
$\epsilon_o$ & Path-pruning threshold & $0.01$ \\
$\epsilon$ & Chance-constraint risk level & $0.10$ \\
$N_{\max}$ & Maximum number of retained scenarios & $5$ \\
$c_{mn}$ &  Manoeuvre cost coefficients in~\eqref{eq:cost_coupledimm} &
$\left[\begin{smallmatrix}
7 & 6 & 7 \\
3 & 1 & 3 \\
12 & 10 & 12
\end{smallmatrix}\right]$ \\
\bottomrule
\end{tabular}
\end{table}

\subsubsection{Observations and Results}

Fig.~\ref{fig:modedistributioncase1} shows the estimated mode beliefs of SV1 during the lane-change interaction. The retained root set evolves from \(K\) to \(\{K,R\}\) at \(15.07~\mathrm{s}\), becomes \(R\)-only between \(15.61~\mathrm{s}\) and \(17.62~\mathrm{s}\), returns to \(\{K,R\}\) during manoeuvre completion, and becomes \(K\)-only again after \(19.33~\mathrm{s}\). This evolution is consistent with the physical lane-change process and enables the downstream rollout to propagate both manoeuvre hypotheses only during the transitional stages.

The right-hand inset compares the proposed model with the constant-acceleration (CA) baseline. Both models activate the \(R\)-mode hypothesis at a similar time, whereas the proposed model returns to a lane-keeping-dominated belief earlier after manoeuvre completion. Specifically, the CA \(R\)-mode probability remains above \(\epsilon_r\) until \(21.97~\mathrm{s}\), compared with \(19.33~\mathrm{s}\) for the proposed model. Thus, in this controlled case, incorporating acceleration information produces a more prompt post-manoeuvre belief recovery.

\begin{figure}[t]
\captionsetup{font=footnotesize}
\centering
\includegraphics[width=\columnwidth]{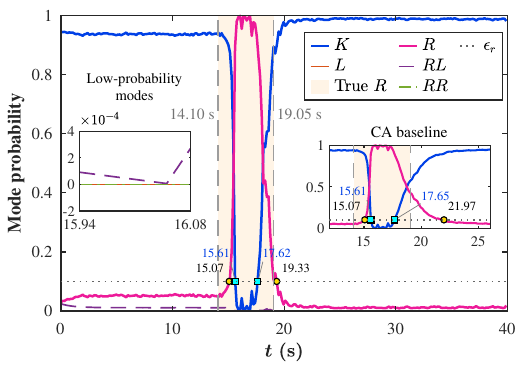}
\caption{Mode-belief evolution of SV1 in Case~1. The dotted
line marks $\epsilon_r$, and the right inset compares the $R$-mode
belief with the CA baseline.}
\label{fig:modedistributioncase1}
\end{figure}

Fig.~\ref{fig:branch_acccase1} shows the mode-conditioned longitudinal-acceleration estimates used for branch-wise SV prediction. The thin curves correspond to the candidate manoeuvre modes, while the highlighted segments indicate the retained modes whose probabilities exceed threshold. During the lane-change interval from \(14.10~\mathrm{s}\) to \(19.05~\mathrm{s}\), the retained estimates broadly follow the ground-truth acceleration trend and remain consistent with the belief evolution in Fig.~\ref{fig:modedistributioncase1}. This indicates that the retained roots provide coherent mode-conditioned acceleration information for posterior-rooted prediction. An auxiliary comparison of the mixed acceleration estimate with the CA baseline, including its \(\pm2\sigma\) uncertainty band, is provided in Section~S4 of the supplementary material.

\begin{figure}[t]
\captionsetup{font=footnotesize}
\centering
\includegraphics[width=\columnwidth]{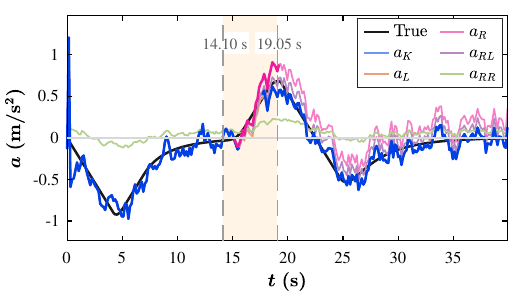}
\caption{Mode-conditioned longitudinal-acceleration estimates
of SV1 in Case~1. Highlighted segments correspond to the
retained posterior roots.}
\label{fig:branch_acccase1}
\end{figure}

Fig.~\ref{fig:snapshotcase1} visualizes the retained posterior-rooted prediction branches constructed from the inferred mode beliefs in Fig.~\ref{fig:modedistributioncase1} and the mode-conditioned acceleration estimates in Fig.~\ref{fig:branch_acccase1}. At $t=0~\mathrm{s}$, only $K$ exceeds the posterior-root threshold, and therefore the rollout starts from a single lane-keeping root; after path pruning, only the dominant branch $K|K\rightarrow K\rightarrow K$ is retained. 
Around $t=15.45~\mathrm{s}$, following the threshold crossing at $15.07~\mathrm{s}$, both $K$-rooted and $R$-rooted branches are retained, representing the coexistence of lane-keeping and right-lane-change hypotheses. 
As the manoeuvre develops, multiple branches are retained from the posterior-root set, reflecting uncertainty in both the current manoeuvre root and its subsequent mode evolution. 
The downstream planner therefore evaluates the EV decision against all retained branches rather than a single nominal SV1 prediction. 
After $t=19.35~\mathrm{s}$, the retained root set returns to $K$ only, and the rollout is again dominated by a single lane-keeping prediction branch.

The corresponding high-level decision and speed histories are shown together in Fig.~\ref{fig:decision_velocity}. When the retained predictions indicate a potential cut-in risk associated with SV1, the EV selects a left-lane avoidance manoeuvre and temporarily enters the deceleration mode. Its speed decreases accordingly during this risk-response stage. After the interaction risk is reduced, the EV returns to the cruising mode and its speed gradually recovers.

\begin{figure}[h]
   \captionsetup{font=footnotesize}
    \centering    \includegraphics[width=0.49\textwidth]{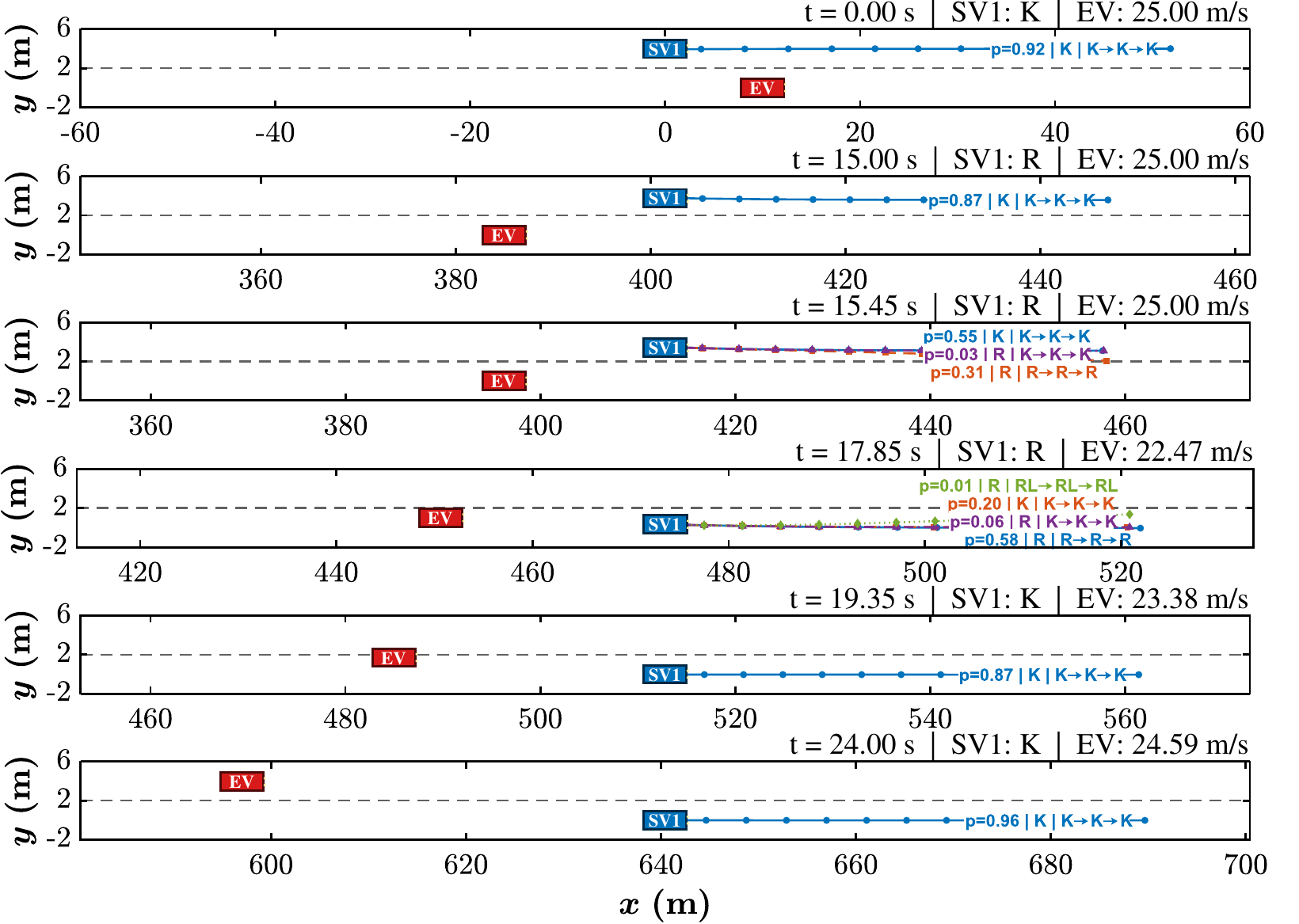}
    \caption{Posterior-rooted predictions of SV1 and the
    corresponding EV states in Case~1. A branch
    $m_0|m_1\!\rightarrow\!m_2\!\rightarrow\!m_3$ contains
    posterior root $m_0$ and predicted modes
    $m_1\!\rightarrow\!m_2\!\rightarrow\!m_3$.}
    \label{fig:snapshotcase1}
\end{figure}
\begin{figure}[h]
   \captionsetup{font=footnotesize}
    \centering
    \includegraphics[width=0.49\textwidth]{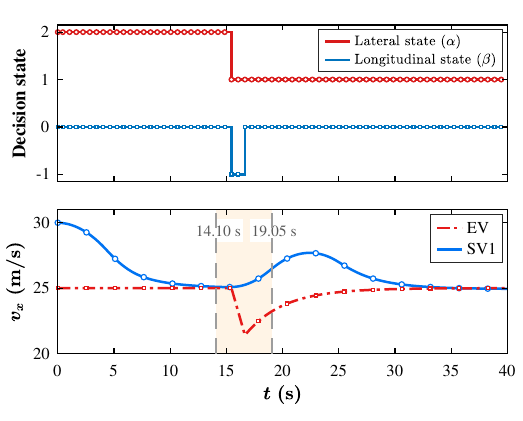}
    \caption{High-level EV decision states (top) and longitudinal speeds of the EV and SV1 (bottom) in Case~1.}
    \label{fig:decision_velocity}
\end{figure}

\subsection{Case 2: Real-world replay validation on the highD dataset}

Case~2 evaluates the proposed framework using 212 naturalistic cut-in scenes extracted from Recordings~15-24 of the highD dataset~\cite{highDdataset}. The evaluation considers two complementary aspects: SV-side validation examines whether the inference module provides decision-relevant posterior roots and branch-wise acceleration information, while EV-side validation assesses the resulting decision-making performance in representative and batch replay settings. Together, these evaluations connect latent-mode inference and posterior-rooted prediction with downstream EV planning in naturalistic traffic interactions.

\subsubsection{SV-side validation: posterior roots and acceleration information}
\paragraph{Scenario selection and validation setup}

In each selected scene, the lane-changing vehicle is treated as the target SV, while the following vehicle in the target lane is used as the recorded reference EV. This selection ensures that every scene contains both a valid lane-change event and a corresponding target-lane interaction for downstream decision-making. The manoeuvre state set is
\(\mathcal{S}^{\mathrm{SV}}=\{K,L,R,RL,RR\}\), and the posterior-root threshold is set to \(\epsilon_r=0.10\). Additional representative replay geometries from both traffic directions are provided in Section~S5 of the supplementary material.

\paragraph{Representative inference results}

Figs.~\ref{fig:highd_r19s112_belief} and~\ref{fig:highd_r19s112_acc} present the inference results for a representative cut-in scene from Recording~19, scene~112. As shown in Fig.~\ref{fig:highd_r19s112_belief}, the belief is initially dominated by the lane-keeping mode \(K\). As the target SV approaches the cut-in, the left-lane-change mode \(L\) becomes dominant before the lane-crossing instant. Its probability subsequently decreases, and \(K\) becomes dominant again as the manoeuvre is completed. The resulting posterior-root evolution is therefore consistent with the observed cut-in process.

The mode-conditioned acceleration estimates in Fig.~\ref{fig:highd_r19s112_acc} capture the main trend of the reference acceleration. In particular, the estimates associated with the retained roots remain close to the reference during the main cut-in interval, including the deceleration stage after lane crossing. This shows that the inferred posterior roots provide coherent branch-wise acceleration information for downstream prediction.

\begin{figure}[t]
\captionsetup{font=footnotesize}
\centering
\includegraphics[width=0.49\textwidth]{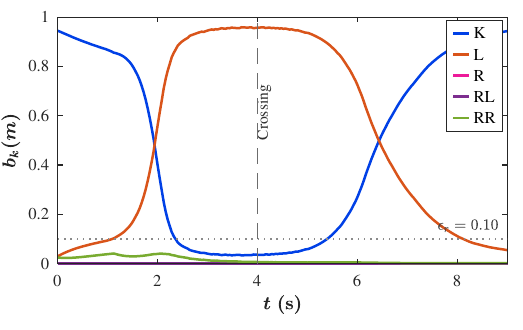}
\caption{Mode-belief evolution in the representative highD
scene. The dashed and dotted lines mark the lane crossing and
$\epsilon_r=0.10$, respectively.}
\label{fig:highd_r19s112_belief}
\end{figure}

\begin{figure}[t]
\captionsetup{font=footnotesize}
\centering
\includegraphics[width=0.49\textwidth]{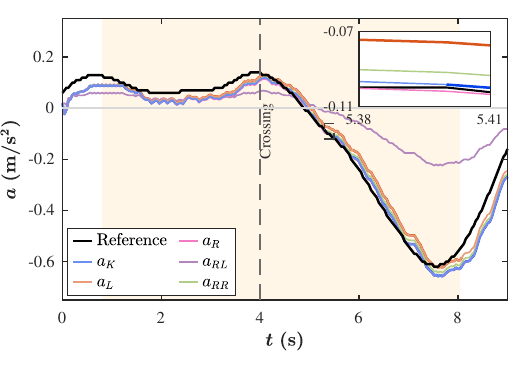}
\caption{Mode-conditioned longitudinal-acceleration estimates
in the representative highD scene. The black curve is the
reference, and highlighted segments correspond to retained
roots.}
\label{fig:highd_r19s112_acc}
\end{figure}

\paragraph{Batch inference evaluation}

The quantitative results are summarised in Table~\ref{tab:highd_batch_sv}. The recorded lane-change mode is activated in \(99.53\%\) of the scenes and retained over \(83.73\%\) of the detected manoeuvre duration on average. It is also retained at the lane-crossing instant in \(98.58\%\) of the scenes, with a mean activation lead time of \(2.32~\mathrm{s}\). These results show that the observed manoeuvre hypothesis is generally identified before the safety-critical crossing stage and retained persistently throughout the interaction.

At the third prediction step, the retained scenario set covers the recorded future lane in \(99.51\%\) of the valid replay samples. The active-set acceleration RMSE is \(0.0298~\mathrm{m/s^2}\), indicating that the retained roots also provide acceleration estimates consistent with the recorded motion. Therefore, the inferred posterior roots contain both manoeuvre and branch-wise state information required for downstream posterior-rooted prediction.

\begin{table}[h]
\centering
\caption{Batch evaluation results on selected highD cut-in scenarios}
\label{tab:highd_batch_sv}
\begin{tabular}{lc}
\toprule
\textbf{Metric} & \textbf{Value} \\
\midrule
Scene-level activation success & 99.53\% \\
Duration coverage & 83.73\% \\
Crossing-time activation success & 98.58\% \\
Mean activation lead time before crossing & 2.32 s \\
Lane coverage at horizon 3 & 99.51\% \\
Active-set acceleration RMSE & 0.0298 m/s$^2$ \\
\bottomrule
\end{tabular}
\end{table}

Despite the high overall activation rate, missed activations may occur when the lateral motion is gradual or weak, providing insufficient evidence to distinguish the lane-change mode from the competing lane-keeping mode under the fixed manoeuvre reference. A representative challenging case and its detailed diagnosis are provided in Section~S6 of the supplementary material.

\subsubsection{EV-side validation: decision-making in replayed cut-in interactions}

\paragraph{Representative EV-side replay example}

Recording~17, scene~099 is selected for detailed EV-side analysis. The recorded cut-in vehicle is treated as SV1, while the target-lane following vehicle is used as the recorded reference EV (EVR). The proposed framework generates an algorithm-controlled EV (EVC), whose decisions account for both SV1 and the other vehicles in the local replayed traffic context.

Fig.~\ref{fig:highd_ev_r17s99_snapshot} illustrates four representative stages of the replayed interaction. At \(t=3.00~\mathrm{s}\), the trajectory of EVC has begun to diverge from that of EVR owing to their different driving strategies. At \(t=5.64~\mathrm{s}\), SV1 has entered Lane~2 and continues to decelerate, while Vehicle~786 approaches in Lane~3. The adjacent-lane traffic makes lateral avoidance less preferable, and EVC therefore remains in its current lane and responds through longitudinal deceleration. This response persists through \(t=9.00 ~\mathrm{s}\), by which time SV1 has completed its lane change. Although the retained predictions no longer indicate a further left-lane-change intention of SV1, the presence of Vehicle~786 still precludes EVC from selecting a more efficient left-lane manoeuvre. Consequently, EVC continues to decelerate and increases its longitudinal separation from SV1. The high-level decision and speed histories in Fig.~\ref{fig:decision-velocity_r17s99} are consistent with this sequence.

 This example demonstrates that the proposed framework combines the retained posterior-rooted predictions of SV1 with the surrounding traffic context to produce a context-dependent, safety-aware EV decision.

\begin{figure}[h]
   \captionsetup{font=footnotesize}
    \centering
    \includegraphics[width=0.49\textwidth]{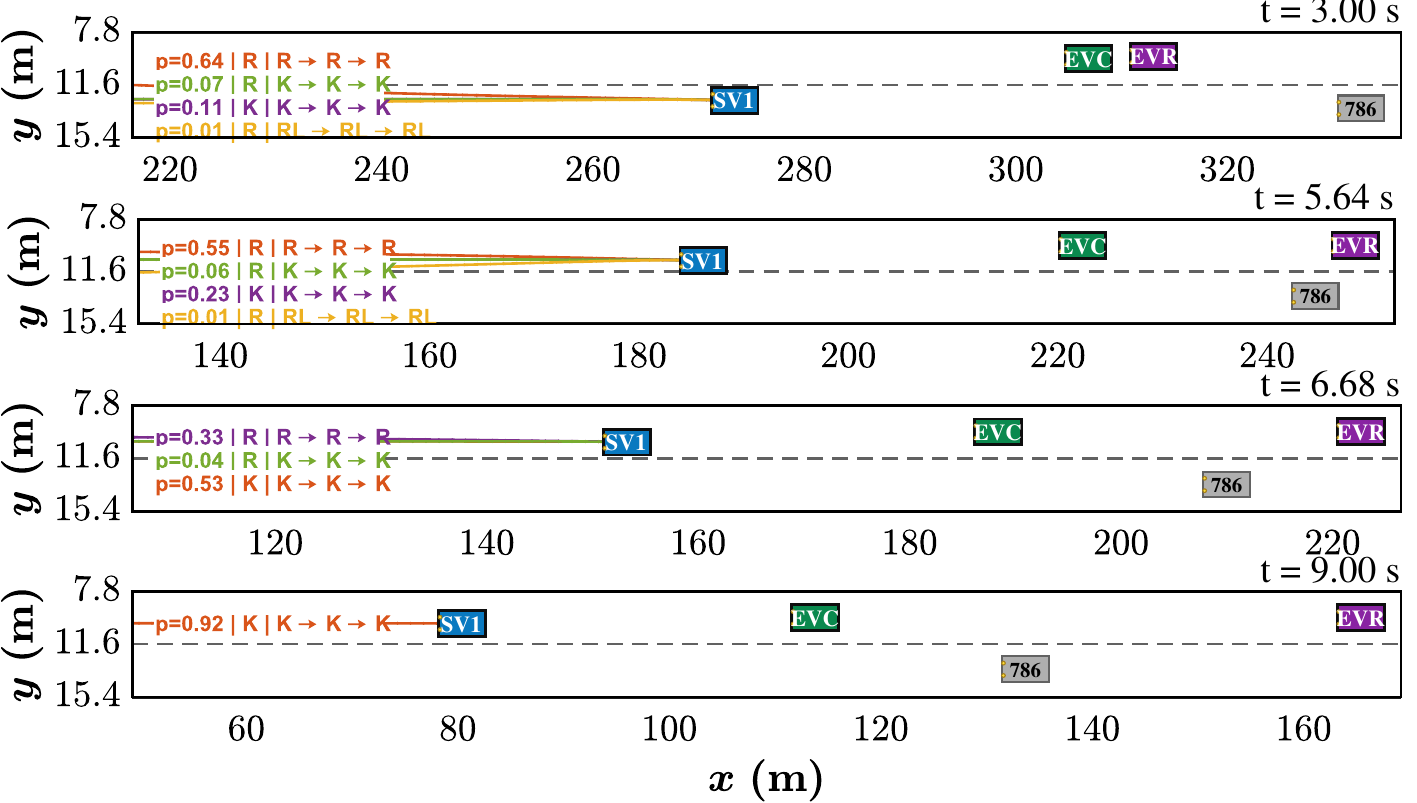}
    \caption{Representative stages of the EV-side highD replay
        (Recording 17, scene 099).}
    \label{fig:highd_ev_r17s99_snapshot}
\end{figure}
\begin{figure}[h]
   \captionsetup{font=footnotesize}
    \centering
    \includegraphics[width=0.49\textwidth]{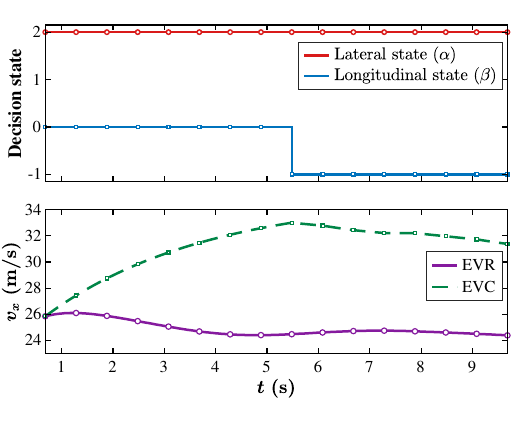}
    \caption{High-level decision states (top) and longitudinal
    speeds of EVC and EVR (bottom) in the representative highD
    replay.}
    \label{fig:decision-velocity_r17s99}
\end{figure}
\paragraph{EV-side batch evaluation}

The proposed EV-side planner is evaluated in 212 replay-based highD cut-in scenarios, of which 210 are completed; the two incomplete runs terminate due to insufficient recorded spatial path support. The framework controls only the EVC, while SV1 follows its recorded trajectory without responding to the EVC. Background vehicles follow their recordings unless affected directly by the EVC or indirectly by other responding vehicles. For affected vehicles, the simulation environment applies IDM-based longitudinal responses and local yielding rules. Arc-length parameterization preserves their recorded path geometry while allowing motion timing to change.

Table~\ref{tab:highd_batch_ev} reports an EVC collision rate of \(0\%\) across all 210 completed scenarios, supporting the framework's collision-avoidance performance in these replay-based tests. The median and 5th-percentile minimum gaps further indicate generally maintained clearance margins, while the high solve success rates at both optimisation levels indicate reliable solver operation across the evaluated scenarios.

In the replay-based setup, SV1 follows its recorded trajectory without adapting to the EVC's position, which can lead to particularly close cut-in interactions. In Recording 24, scene 106, SV1 cut in while longitudinally close to the EVC. Although the EVC accelerated and passed ahead of SV1 without collision, the minimum physical gap was only \(0.622~\mathrm{m}\). Snapshots of this cut-in interaction are provided in Section S7 of the supplementary material.

\begin{table}[htbp]
\centering
\captionsetup{font=footnotesize, skip=6pt}
\caption{EV-side batch evaluation results on 212 selected highD cut-in scenarios}
\label{tab:highd_batch_ev}
\setlength{\tabcolsep}{4pt}
\begin{tabular}{llc}
\toprule
\textbf{Category} & \textbf{Metric} & \textbf{Value} \\
\midrule
Dataset scale & Valid scenarios & 210 \\
Safety & EVC Collision rate & 0\% (0/210) \\
Safety & Observed minimum gap & 0.622 m \\
Safety & 5th-percentile minimum gap & 7.433 m \\
Safety & Median minimum gap & 26.078 m \\
Solver & High-level solve success rate & 99.94\% (3,394/3,396)  \\
Solver & Low-level MPC solve success rate & 100\% (50,940/50,940) \\
\bottomrule
\end{tabular}
\end{table}

\section{Conclusion}\label{V}

This paper presented a posterior-rooted HMDP-MPC framework for safety-aware decision-making under latent and uncertain SA behaviours. Posterior mode beliefs and mode-conditioned Gaussian state estimates define multiple rollout roots, from which future mode transitions and continuous-state uncertainties are propagated. Logical and probability-based pruning then produces compact scenarios that are incorporated into the EA planner through chance constraints, enabling decisions to account for coupled hybrid behavioural uncertainty without propagating the full scenario tree.

The framework was validated through a controlled cut-in experiment and 212 naturalistic highD replays. The observed lane-change mode was retained at lane crossing in 98.58\% of scenes, while the retained scenarios achieved 99.51\% lane coverage at the third prediction step. The downstream EV evaluation achieved a median minimum gap of 26.078 m. These results demonstrate the effectiveness of posterior-rooted scenario generation for compact and safety-aware decision-making under hybrid uncertainty. Future work will consider richer interactive behaviours, non-Gaussian uncertainty, and broader autonomous-system applications.

\section*{Author contributions}

CRediT: \textbf{Siyuan Li:} Writing -- original draft, Conceptualization,
Formal analysis, Data curation, Investigation, Methodology,
Software, Validation, Visualization;
\textbf{Chengyuan Liu:} Writing -- review \& editing, Supervision, Resources, Conceptualization, Formal analysis, Investigation, Methodology,  Validation;
\textbf{Xuefang Li:} Writing -- review \& editing, Validation, Methodology, Conceptualization;
\textbf{Wen-Hua Chen:} Writing -- review \& editing, Supervision, Investigation, Methodology, Conceptualization.

\section*{Disclosure statement}

The authors declare that they have no known competing financial or non-financial interests.

\section*{Funding}

No funding was obtained for this work.

\section*{Data availability statement}

The highD dataset used in this study is available
from the dataset provider at
\url{https://levelxdata.com/highd-dataset/},
subject to its licensing terms and access approval.

\section*{Declaration of generative AI use}

During the preparation of this manuscript, the
authors used ChatGPT (OpenAI, GPT-6)
to assist with grammar check and language editing. No figures or
research data were generated using AI. The authors
have reviewed and edited the manuscript, verified
its originality and accuracy, and take full
responsibility for its content, including the
references. The authors have also reviewed the
tool's terms of use and confirmed its suitability
for publication.

\ifCLASSOPTIONcaptionsoff
  \newpage
\fi




\bibliographystyle{IEEEtran}
\bibliography{bibtex/bib/IEEEexample}









\end{document}